\documentclass[]{aastex631}

\usepackage{url} 
\usepackage{amsmath,amssymb}
\usepackage{soul}
\usepackage{natbib}

\received{November 2, 2026}
\accepted{December 3, 2026}

\submitjournal{ApJ}

\begin{document}

%
%

\title{The Challenges in Investigating Coronal Mass Ejections and Stream Interaction Regions from Multiple Sub-L1 Monitors: Example of 2023 November 24--December 21 Period.
}

\author[0000-0002-1890-6156]{No\'{e} Lugaz}
\affiliation{Institute for the Study of Earth, Oceans, and Space, University of New Hampshire, Durham, NH, USA}

\author[0000-0002-5996-0693]{Bin Zhuang}
\affiliation{Institute for the Study of Earth, Oceans, and Space, University of New Hampshire, Durham, NH, USA}

\author[0000-0002-2917-5993]{Charles~J. Farrugia}
\affiliation{Institute for the Study of Earth, Oceans, and Space, University of New Hampshire, Durham, NH, USA}

\author[0000-0002-0973-2027]{Nada Al-Haddad}
\affiliation{Institute for the Study of Earth, Oceans, and Space, University of New Hampshire, Durham, NH, USA}

\author[0009-0001-4878-9157]{Sahanaj Aktar Banu}
\affiliation{Institute for the Study of Earth, Oceans, and Space, University of New Hampshire, Durham, NH, USA}

\author[0000-0002-6035-1254]{Adolfo Santa Fe Due\~nas}
\affiliation{Institute for the Study of Earth, Oceans, and Space, University of New Hampshire, Durham, NH, USA}

\author[0000-0003-3752-5700]{Antoinette~B. Galvin}
\affiliation{Institute for the Study of Earth, Oceans, and Space, University of New Hampshire, Durham, NH, USA}



\begin{abstract}
During 2023 November 24--December 21, Solar Orbiter and the Solar-Terrestrial Relations Observatory A (STEREO-A) were sunward of L1 and within $\pm$ 15$^\circ$ of the Sun-Earth line,  with STEREO-A west and Solar Orbiter east it. Multiple high-speed solar wind streams, stream interaction regions (SIRs) and coronal mass ejections (CMEs) are measured by one, two or all three spacecraft. A complex CME event resulting from the interaction of two CMEs is measured at all three spacecraft on November 30 -- December 2, indicating that such complex events can be measured over 17$^\circ$ in longitude. However, its main magnetic ejecta  has all the characteristics of a magnetic cloud at L1 and STEREO-A but not at Solar Orbiter, indicating that magnetic cloud characteristics might only extend over a nearly circular region of radius 0.1~au.
Overall, the CME-driven shocks impact STEREO-A after L1 despite STEREO-A being at smaller heliocentric distances, whereas the magnetic ejecta arrive in the expected order. This suggests that the CME shocks, but not the ejecta, may have a western tilt of about 10$^\circ$ with respect to the radial direction, consistent with their interaction with the Parker spiral. Our findings imply that each degree of longitudinal separation east (west) of the Sun-Earth line is equivalent to 0.003~au of added (removed) upstream distance, affecting the lead times for future sub-L1 missions. Different optimal time delays for CME and SIR features highlight that using such data for space weather forecasting is not straight-forward.
\end{abstract}

\section{Introduction}

Interest has recently grown in increasing the lead time of space weather forecasting by using {\it in situ} measurements taken sunward of the first Sun-Earth Lagrangian point (hereafter from sub-L1). Such measurements are expected to improve current lead times of about 20--60 minutes that are obtained using real-time measurements from spacecraft at the L1 point: the Advanced Composition Explorer \citep[ACE,][]{Stone:1998}, DSCOVR \citep[]{Lotoaniu:2022}, the Interstellar Mapping and Acceleration Probe \citep[IMAP,][]{McComas:2025} with I-ALiRT \citep[]{Lee:2025} and NOAA Space weather Observations at L1 to Advance Readiness (SOLAR-1). 

The ability of {\it in situ} measurements from sub-L1 to improve the lead time of forecasts was first highlighted in \citet{Lindsay:1999} using Pioneer Venus Orbiter data and was recommended in the review of \citet{Morley:2020}. More recently, a case study using real time data from the Solar-Terrestrial Relation Observatory-A \citep[STEREO-A,][]{Kaiser:2008} was published in \citet{Weiler:2025} demonstrating an improvement to about 3 hours for the 2024 May extreme event by using STEREO-A data at 0.957~au rather than L1 data at 0.99~au. \citet{Laker:2024} performed hindsight analyses of Solar Orbiter plasma and magnetic field data for events measured up to 0.5~au sunward of L1  in March 2022. Recently, \citet{Davies:2026} showcased the real-time forecasting of two CMEs that impacted Earth in March 2024 and were measured by Solar Orbiter at 0.38--0.44~au. Real-time forecasts of the geomagnetic indices were performed 4--15 hours before the CME-driven shock impacted L1, and the peak Dst was accurately predicted for one of the events, and underestimated by $\sim 30$\% for the other.  \citet{Lugaz:2025} used 10 months of data by STEREO-A around the time it crossed the Sun-Earth line in August 2023. They showed that forecasts of the disturbance storm time (Dst) index using these data can provide a 3--5 hour lead time with, on average, a 30--50\% increase in the root mean square error of the Dst using STEREO-A data rather than L1 data. \citet{Weiler:2026} followed up on this study by analyzing all 47 moderate and intense geomagnetic storms that occurred when STEREO-A was within $\pm$ 15$^\circ$ from the Sun-Earth line in 2022--2024. 26 out of these 47 events were correctly predicted using STEREO-A data, including 14 of the 16 intense geomagnetic storms that occurred during this time period. Overall, these studies highlight the fact that sub-L1 measurements are almost certainly useful to improve the lead time of space weather forecasting while maintaining a relatively high accuracy. However, open questions remain regarding the optimal separation in both heliocentric distance and longitude between Earth and the sub-L1 monitor. 

In parallel, mission concepts have been proposed to provide such sub-L1 measurements. Two main early concepts include the Space Weather Diamond of \citet{StCyr:2000b}, a four-spacecraft mission in Sun-Earth distant retrograde orbits (hereafter, DROs) and various versions of solar wind sentinels as proposed in the 2004 Heliophysics Decadal Survey and typically powered by solar sails \citep[e.g., see][]{West:1996, West:2005}. A single-spacecraft CubeSat mission, HENON \citep[]{Cicalo:2025} is expected to be launched into a DRO in early 2027 and a mission concept of a constellation of four spacecraft on a DRO as proposed to NASA in 2022 is described in \citet{Lugaz:2024b}. The European Space Agency (ESA) is considering an update on the Space Weather Diamond concept as a space weather mission, currently referred to as SHIELD and planned for the early-to-mid 2030s \citep[see for example discussion in][]{Cicalo:2025,Moestl:2026b}. In terms of solar sail space weather missions, recent concepts include SWIFT \citep[]{Akhavan-Tafti:2023} and Solar Cruiser \citep[]{Pezent:2021}. 


Two key issues with sub-L1 measurements are the focus of the current article: (1) how does having a constellation, rather than a single spacecraft, sunward of L1, improve our understanding of coronal mass ejections (CMEs) and stream interaction regions (SIRs), and (2) how do various separations in longitude and heliocentric distances affect the time delay between measurements by sub-L1 monitors and L1. These two questions are critical to use future real-time measurements by sub-L1 monitors to forecast the solar wind plasma and magnetic field measurements that are to impact Earth. \citet{Laker:2024} used primarily Solar Orbiter data to constrain ensemble runs from the ELlipse Evolution model based on Heliospheric Imager observations (ELEvoHI) model \citep[]{Rollett:2016,Amerstorfer:2018}, while comparing the magnetic field inside the measured coronal mass ejection in terms of orientation as obtained by flux rope fit. \citet{Davies:2026} used a similar procedure but added power-law scaling to forecast the CME magnetic field at Earth and to forecast the Dst using measurements from Solar Orbiter.  Using measurements only available in real-time, this provided a relatively accurate forecast of the minimum Dst for two CMEs. The time-shifting was done using the ELEvo (ELlipse Evolution) model predictions. The ELEvo and ELEvoHI models rely on the simple drag-based model of \citet{Vrsnak:2013} and do not take into consideration the longitude separation, therefore it does not allow an in-depth discussion of the proper way to time shift the data. 

This issue of time shifting was briefly discussed in \citet{Lugaz:2025}, where an a posteriori approach was used (i.e. not applicable to real-time forecasting) of maximizing the correlation of southward magnetic field ($B_z$) measurements. However, the authors noted that there was a difference in the best time shift between the time periods when STEREO-A was east vs.\ west of the Sun-Earth line. This difference could not be explained only by the difference in heliocentric distance during these two periods. Quantitatively, the forecasting lead time for the period when STEREO-A was east of the Sun-Earth line was about 25 minutes larger than what would be expected from radial propagation and it was about 10 minutes lower than expected when STEREO-A was west of the Sun-Earth line. 

The issue of time-shifting was also discussed in more detail in \citet{Weiler:2026} who used the OMNI-2 procedure \citep[]{King:2005} to propagate the measurements to the nose of the magnetopause. The meaning of this method is further discussed in the present article.  In general, they found significantly higher lead times for CMEs during time periods when STEREO-A was east of the Sun-Earth line (see their Figure~3). In fact, the longitudinal separation between STEREO-A and the Sun-Earth line showed a higher correlation with the lead time of the forecast than the difference in heliocentric distance between STEREO-A and Earth. One of the goals of the current article is to further investigate different ways to propagate sub-L1 data to L1 and to analyze these data to improve our understanding of the geometry of CMEs when they reach 1~au.

The rest of the article is organized as follows. In Section~\ref{sec:method}, we briefly describe the data used and different methods to time shift data to L1. In Section~\ref{sec:event}, we discuss a month-long time period in late November-December 2023 during which STEREO-A, Solar Orbiter and {\it Wind} measured multiple CMEs, stream interaction regions (SIRs) and energetic storm particle (ESP) events. We dive deeper into the differences and similarities in the three-spacecraft measurements during two time periods. We then discuss various ways to timeshift the data in Section~\ref{sec:time}.
In Section~\ref{sec:discussion}, we discuss the results in terms of the interaction of CMEs with the Parker spiral and the global structure of CMEs and consequences for space weather forecasting. In Section~\ref{sec:conclusion}, we conclude.

\section{Data and Method}\label{sec:method}

Hereafter, we use solar wind plasma and interplanetary magnetic field (IMF) data from (1) Solar Orbiter \citep[]{Mueller:2020}, including the Proton Alpha Sensor (PAS) from the Solar Wind Analyser suite \citep[SWA][]{Owen:2020}, the magnetometer \citep[]{Horbury:2020} and the energetic particle suite \citep[]{Rodriguez:2020}, (2) STEREO-A \citep[]{Kaiser:2008}, including proton measurements from PLASTIC \citep[]{Galvin:2008}, magnetic field and energetic particle measurements from IMPACT \citep[]{Luhmann:2008} including SEPT \citep[]{Muller:2008}, and, (3) {\it Wind} at L1 \citep[]{Wilson:2021}, including the magnetic field investigation \citep[MFI][]{Lepping:1995} and plasma and energetic particle measurements from 3DP \citep[]{Lin:1995}.

For L1 measurements, the difference in heliocentric distance from a spacecraft on an orbit around L1 to Earth is at least a factor of 2 (or 4 for ACE, DSCOVR and IMAP) greater than the difference in the non-radial direction. For measurements taken by STEREO-A, Solar Orbiter or future sub-L1 missions, the non-radial separation may be of similar scale or larger than the radial separation \citep[see also discussion in ][]{Moestl:2026b}. This, therefore, must be taken into account when time shifting the data to Earth. We list four main ways to propagate the data, namely,

\begin{eqnarray}
\Delta\,t &= & \frac{\Delta\,x}{V} \label{eq:radial} \\
\Delta\,t &= & \frac{\Delta\,y}{V_{corotation}} \label{eq:corot} \\
\Delta\,t &= & \frac{\Delta\,x}{V} + \frac{\Delta\,y}{V_{corotation}} \label{eq:rad_corot}\\
\Delta\,t &= & \frac{\Delta\,x}{V} \left( 1 + \frac{\Delta\,y}{\Delta\,x} \tan\left[\mathit{n} \arctan(V/V_{corotation})\right]\right) = \frac{\Delta\,x}{V} \left( 1 + \frac{\Delta\,y}{\Delta\,x} \tan\alpha\right) \label{eq:OMNI}
\end{eqnarray}

\begin{figure}[!tb]
\centering
\includegraphics[width=0.42\textwidth]{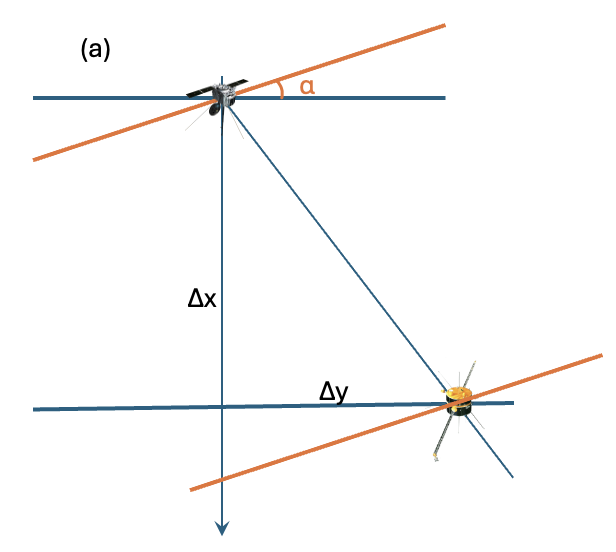}
\includegraphics[width=0.42\textwidth]{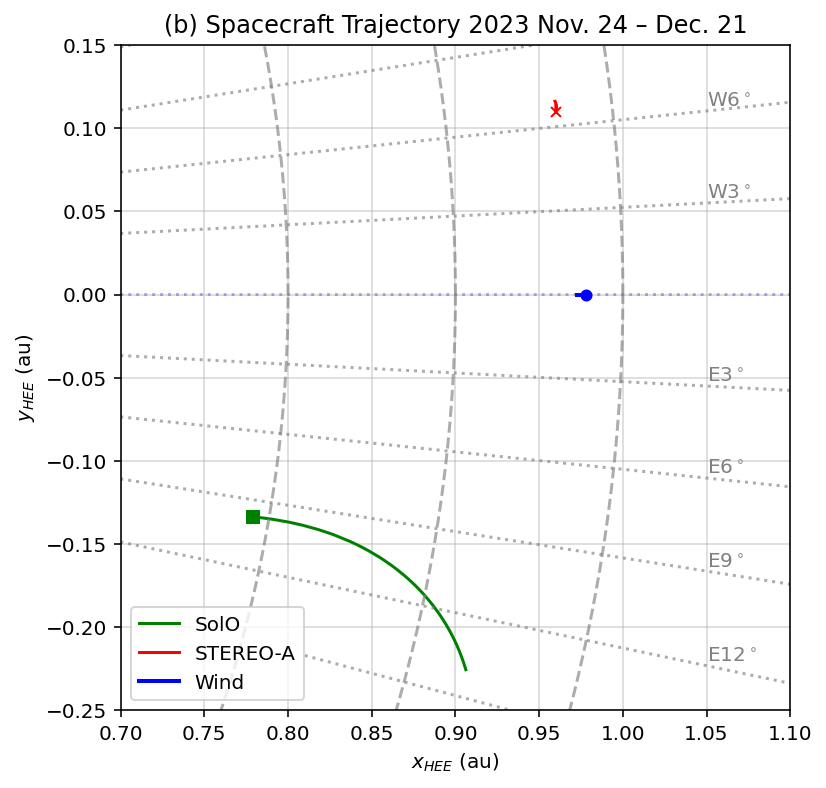}
\caption{(a): Geometry for time-shifting a propagating front from spacecraft 1 to spacecraft 2, separated by $\Delta x$ in the Sun-Earth direction and $\Delta y$ in the transverse direction, inspired by \citet{King:2005}. The orange lines illustrate a tilted planar front at two different times. The angle $\alpha$ denotes the angle relative to the untilted front shown by the blue horizontal lines. (b): Spacecraft trajectory in the ecliptic for the time period under study. The symbols show the spacecraft locations at the start of the period on 2023 November 24. The dashed grey circles are centered on the Sun and with radius of 0.8, 0.9 and 1.0 au, the dotted blue line is the Sun-Earth line, and the dotted grey lines are a longitudinal grid of 3$^\circ$ spacing.} 
\label{fig:first} 
\end{figure}

In each equation, we use the GSE coordinates, where $x$ is along the Sun-Earth direction and $y$ is in the ecliptic. 
The left panel of Figure~\ref{fig:first} shows the geometry behind these equations. The influence of spacecraft separations in the $z$ direction perpendicular to the ecliptic is not considered. In those equations, $V$ is the radial solar wind or transient speed  and $V_{corotation} = r \Omega$ is the corotation speed at the heliocentric distance of the observers. Equation~\ref{eq:radial} corresponds to the time shift associated with a simple radial propagation, neglecting the effects of non-radial separations, corresponding to a shock normal along the $x$ direction. For the spherical front discussed below, $\Delta\,x$ is replaced by $\Delta\,r$, the difference in heliocentric distance between the two observers, which is what is used in the remainder of the work. Equation~\ref{eq:corot} is a simple corotation, neglecting the effects of radial separations. Equation~\ref{eq:rad_corot} corresponds to the equation used in \citet{Allen:2021} to propagate SIR measurements from L1 to Mars or from Solar Orbiter to L1. In equation~\ref{eq:OMNI}, $n$ is a factor determining the relative tilt of the propagating front with respect to the Parker spiral. This equation corresponds to the OMNI-2 procedure as further explained in \citet{King:2005}. For $n=1$, equation~\ref{eq:OMNI} becomes identical to equation~\ref{eq:rad_corot}. This equation was used in \citet{Weiler:2026}. It is derived in GSE (Cartesian) coordinates and therefore assumes that the propagating front has a planar structure with a normal in the $x$ direction if $n=0$. Rather than expressing it in terms of fraction $n$ of the Parker spiral angle, it can also just be expressed in terms of the tilt angle $\alpha$ between the front and the GSE $x$ direction (see Figure~\ref{fig:first}).

For two spacecraft with large non-radial separations, the assumption of a planar front (as drawn in the left panel of Figure~\ref{fig:first}) is very limiting. For example assuming that the normal is by default along the GSE $x$ direction implies that, for any spacecraft off the Sun-Earth line, the front is tilted with respect to the local radial direction. A better but still very simple assumption is to consider that the front is spherical with a radius at 1~au of 1~au. Equation~\ref{eq:radial} corresponds to this assumption, where there are no effect of longitudinal separations. Any more complex shock shape, even simply choosing a different radius of curvature, introduces the effect of the spacecraft location with respect to the CME central direction and significantly complicates the issue. In Appendix~\ref{sec:appendixA}, we derive a version of equation~\ref{eq:OMNI} for this geometry and show how it corresponds to a tilt of the spherical front. For small angles, the difference between the original and new equation~\ref{eq:OMNI} is negligible. 

As done in \citet{Lugaz:2018} and \citet{Lugaz:2025}, we also calculate the timeshift between {\it in situ} measurements from two spacecraft by maximizing the correlation between the variations of the magnetic field strength or the total velocity. When doing so, we first resample all data into 1-minute frequency before determining the best timeshift. We also perform the same time-shifting analysis but minimizing the root mean square error (RMSE) between 1-minute data from two spacecraft.  

\section{2023 November 24 -- December 21 Time Period}\label{sec:event}

On 2023 November 24, Solar Orbiter is at a heliocentric distance of 0.796~au with an angular separation from the Sun-Earth line of $-10^\circ$ in longitude (east) and 4.8$^\circ$ in latitude (north).  STEREO-A is at a heliocentric distance of 0.967~au with a separation from the Sun-Earth line of 6.3$^\circ$ in longitude (west) and $-0.9^\circ$ in latitude (south).
L1 is at 0.978~au at that time (0.974~au on December 21). From this time to December 21, Solar Orbiter moves monotonically away from the Sun and more east of the Sun-Earth line, while STEREO-A continues its normal westward motion. By December 21, STEREO-A is at 0.968~au, 6.8$^\circ$ west of the Sun-Earth line and Solar Orbiter at 0.937~au and $-14.8^\circ$ east of the Sun-Earth line. The right panel of Figure~\ref{fig:first} shows the spacecraft position in the ecliptic during this time period. This is a relatively unique time period with two spacecraft within 0.01--0.18~au sunward of L1 and within $\pm 15^\circ$ in longitude of the Sun-Earth line during an active phase of the solar cycle (about 10 months before the maximum of solar cycle 25).

\subsection{Overview of the IMF and Plasma Measurements at L1}
\begin{figure}[!htb]
\centering
\includegraphics[width=0.78\textwidth]{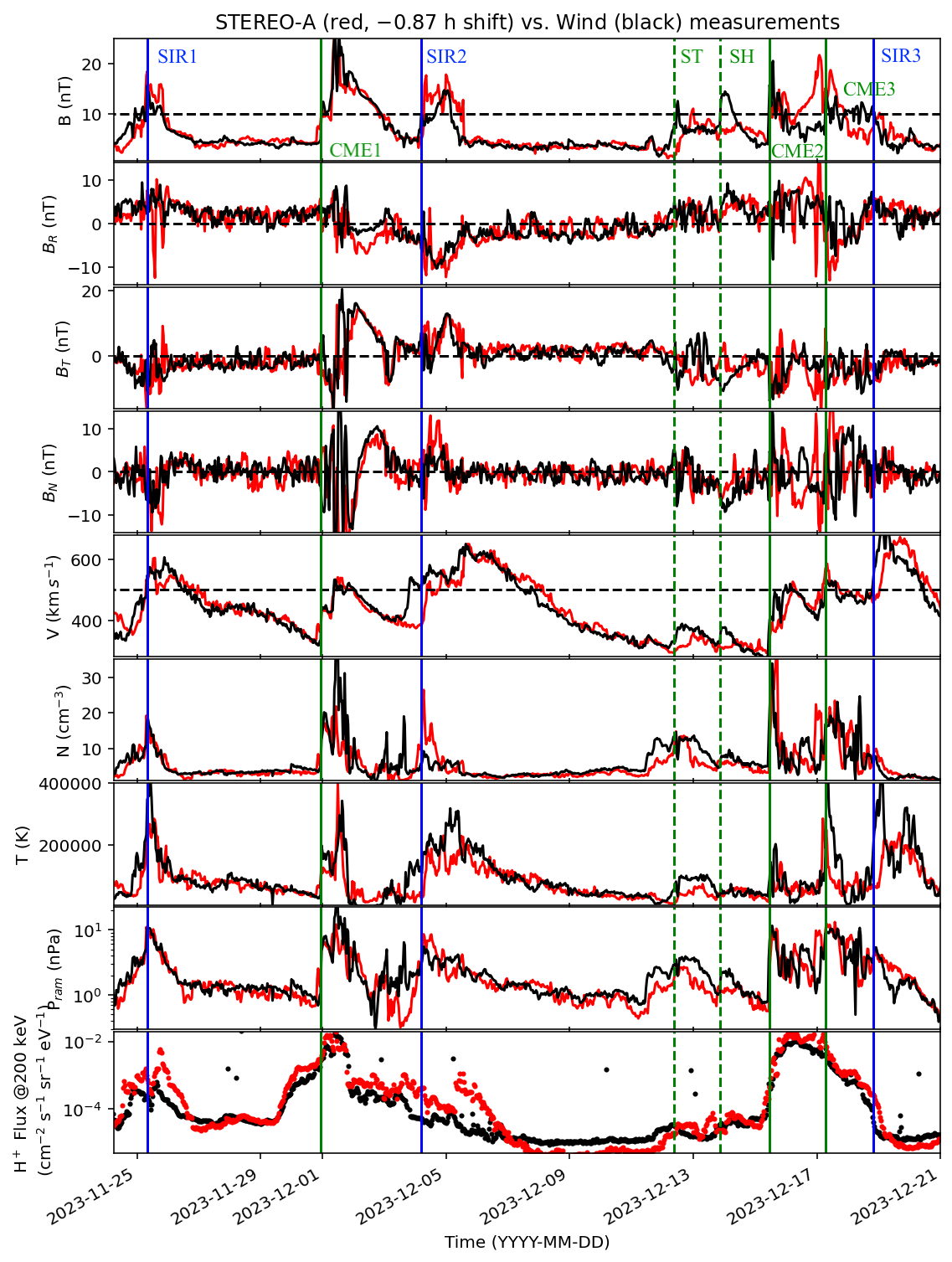}
\caption{Overview of the 2023 November 24 -- December 21 time period as measured by {\it Wind} (black) at L1 and STEREO-A (red) about 6.5$^\circ$ west of the Sun-Earth line and 0.01~au sunward of L1. The panels show from top to bottom, the IMF strength, the $R, T, N$ components of the IMF, the solar wind speed, the proton density and temperature, the dynamic pressure (in log scale) and the flux of protons of energy of 200 keV. The vertical lines show the beginning of the eight features described in the text corresponding to SIRs (blue), CMEs (green) with the ST (Small Transient) and driverless shock (SH) in dash green. Further details in the text.} 
\label{fig:Wind_first} 
\end{figure}

Figure~\ref{fig:Wind_first} shows a top-level view of this time period as measured by {\it Wind} (black) and STEREO-A (red). The STEREO-A data are shifted backwards by 52 minutes, to maximize the correlation in the IMF strength between STEREO-A and {\it Wind} measurements over the entire time period. Once time-shifted, the data are resampled into 40-minute bins for better readability. Looking at the top panel (magnetic field magnitude), there are  eight clear enhancements above 10~nT marked by a vertical line, six of which are associated with solar wind velocity increases to at least 500~km\,s$^{-1}$ (the other two are plotted with dashed lines). In chronological order, we refer to each of them, as: SIR1 on November 25, CME1 starting on late November 30, SIR2 starting on December 4, a potential small transient (ST) on December 12, a small CME or driverless shock (SH) on late December 13 (this and the ST not associated with a velocity above 500~km\,s$^{-1}$), CME2 on December 15, a small CME3 on December 17, followed by SIR3 on December 18. For the CMEs, we mark the time of arrival of the shock or discontinuity. For SIR1 and SIR2, we mark the time of the discontinuity corresponding to the peak in density and dynamic pressure. For SIR3, we mark the beginning of the  HSS. 

SIR1 is a relatively typical ``textbook'' SIR at {\it Wind} with a simultaneous density, temperature, dynamic pressure and magnetic field increase, a rotation of $B_T$ and is followed by a HSS with speeds reaching $\sim$ 600~km\,s$^{-1}$. SIR2 is less clear with only moderate density and dynamic pressure increases and could be associated at {\it Wind} with a small CME-like structure. It is also followed by a HSS reaching over 650~km\,s$^{-1}$. SIR3 is also complex as it occurs just after CME3 but there is again a clear HSS following a compression region. 

CME1 and CME2 are further discussed in Sections~\ref{sec:CME1} and \ref{sec:CME2}, respectively. At {\it Wind}, CME3 consists of a fast forward shock on December 17 at 06:56 UT followed by a ME starting around 21 UT on December 17 and with a possible end time around 6 UT on December 18. The ME has a $B_T<0 $ component with a dominant $B_N$ that rotates from north to south during the event. 

\begin{figure}[!htb]
\centering
\includegraphics[width=0.78\textwidth]{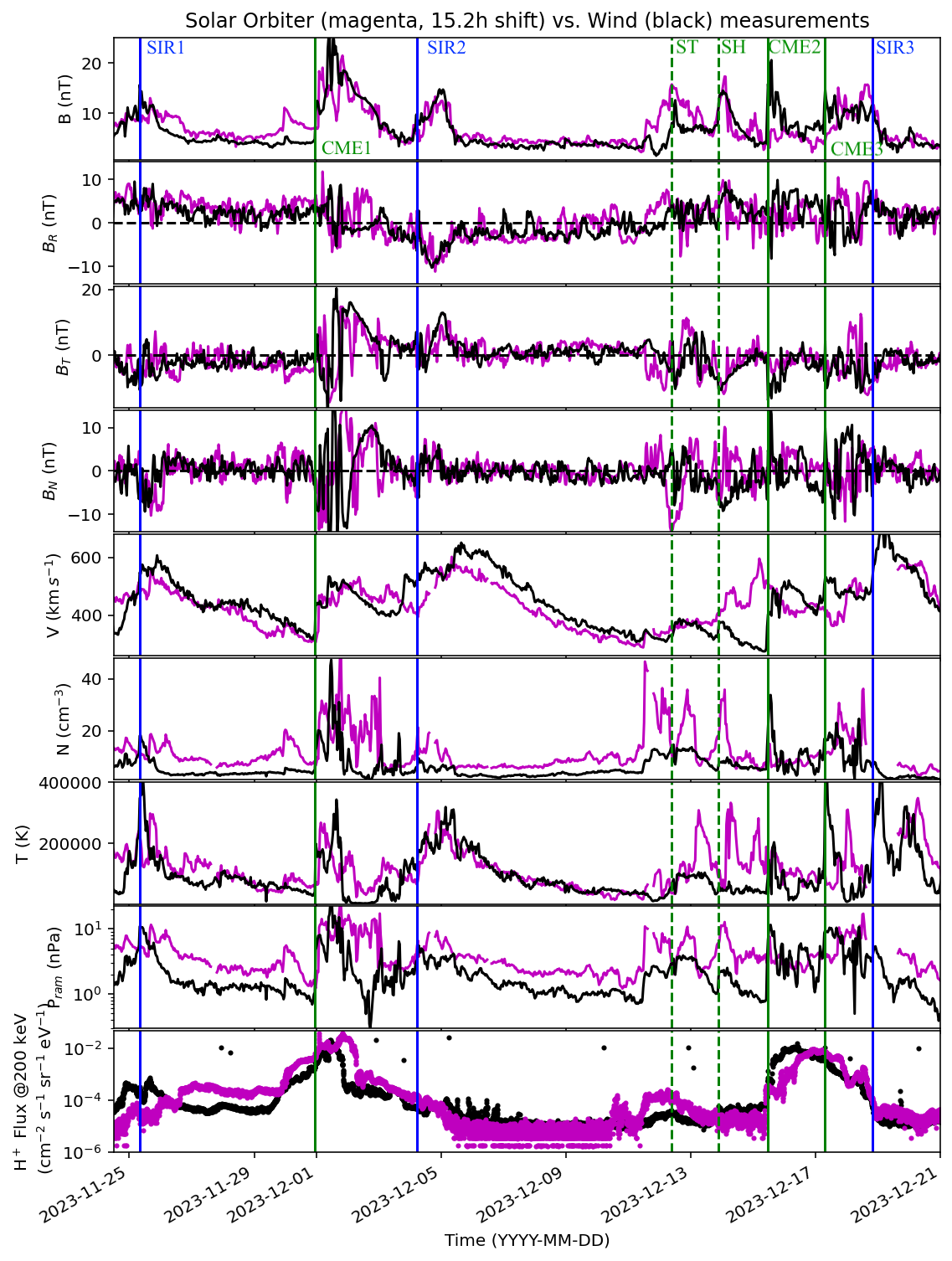}
\caption{Overview of the 2023 November 24 -- December 21 time period as measured by {\it Wind} (black) at L1 and Solar Orbiter (magenta) about 10$^\circ$--15$^\circ$ east of the Sun-Earth line and 0.04--0.18~au sunward of L1. The panels show from top to bottom, the IMF strength, the $R, T, N$ components of the IMF, the solar wind speed, the proton density and temperature, the dynamic pressure (in log scale) and the flux of protons of energy of 200 keV. The vertical lines are at the same location as for Figure~\ref{fig:Wind_first}.} 
\label{fig:SolO_first} 
\end{figure}

\subsection{Overview of the Solar Wind Measurements at STEREO-A and Solar Orbiter}
Figure~\ref{fig:Wind_first} highlights that STEREO-A (plotted in red) observed nearly the same structures as L1, except for the ST and driverless shock. Beside these, the main difference is regarding CME2 and CME3, where STEREO-A observes much stronger magnetic field enhancements. 
Figure~\ref{fig:SolO_first} shows the same time period and plasma and magnetic field quantities as Figure~\ref{fig:Wind_first} but highlighting Solar Orbiter data (in magenta).  No scaling is applied to the data, even though Solar Orbiter, being on average $\sim$0.11~au sunward of L1, would be expected to measure magnetic field about 20\% larger than STEREO-A and L1 (assuming $|B| \propto r^{-1.57}$, where $r$ is the heliocentric distance following \citet{Moestl:2026}). The data is shifted forward by 15 hours 13 minutes to maximize the correlation in the IMF strength between L1 and Solar Orbiter data. Visually, while the data at the two spacecraft have numerous similarities, there are more differences between Solar Orbiter and L1 data than there are between STA and L1 data. This is consistent with the larger longitudinal and radial separations between Solar Orbiter and L1 than between STEREO-A and L1. Overall, CME1, SIR2, SIR3 are clearly measured by Solar Orbiter. During the ST and driverless shock, Solar Orbiter also measures increases in the magnetic field strength. SIR1 only has a moderate compression at Solar Orbiter and CME2 is not clearly visible. Additionally, on December 10 before the ST, there is a CME being measured at Solar Orbiter as there is a shock-like structure with an increase in magnetic field strength and density followed by large non-radial and coherent magnetic fields. These are also further discussed in Section~\ref{sec:CME2}.

\subsection{Overview of the Energetic Particle Measurements}
For simplicity's sake, the analysis of energetic particle measurements focuses on the ion flux around energies of 200~keV as measured by the different spacecraft. Data are taken from {\it Wind}/SOSP around 196~keV, STEREO-A/SEPT around 206 keV and Solar Orbiter/EPD around 203~keV. For {\it Wind}, omnidirectional data is used, while for STEREO-A and Solar Orbiter, omnidirectional data is calculated as the average of detectors. Particles around 200 keV have energies about 100 times larger than the bulk solar wind, and are accelerated both by SIRs, either at the compression region \citep[]{Giacolone:2002, Wijsen:2021} or far anti-sunward from 1~au at the shock \citep[]{Fisk:1980,Richardson:2004c}, and also locally at the CME-driven shock, where they are referred to as energetic storm particles \citep[]{Tsurutani:1985,Cohen:2006}. There are three very clear enhancements both at L1 and STEREO-A (see bottom panel of Figure~\ref{fig:Wind_first}) corresponding to SIR1 (stronger at STEREO-A), CME1 and CME2. The last enhancement has a very long duration (about 3 days) and probably includes also the effects of CME3 and SIR3. STEREO-A also measures a weaker enhancement associated with SIR2. Solar Orbiter also measures the particle enhancements associated with CME1 and CME3, as well as a weaker enhancement associated with the CME on December 10 only measured at Solar Orbiter. The enhancement associated with CME1 around November 30--December 1 is both stronger and longer at Solar Orbiter than at L1, while the enhancement around December 15--18 is very similar. Consistent with the weaker signatures of SIR1 at Solar Orbiter than L1, there is only a weak particle enhancement at Solar Orbiter. We note that the same 15.2 hour time-shifting is used for the whole plot, meaning it is optimized to match the correlation in the magnetic field strength variation between the spacecraft. 

 \begin{table}[htb]
    \caption{Summary of the {\it in situ} measurements from 2023 November 24 to December 21 listing various features, their start and end date (MM/DD format), the spacecraft (SCs) that measured them, the spacecraft heliocentric distance, R, (in au) and longitudinal separation, $\Delta$Long, from L1 (in $^\circ$) and the peak Dst during the transient (N/A when it is not measured at L1). Features appearing in bold are measured by all three spacecraft,  those in normal font by two of the three spacecraft and italicized by only one spacecraft. A $^*$ after a spacecraft name indicates that the measurements of the particular feature by this spacecraft are not clear.}
    \footnotesize
     \centering
     \begin{tabular}{|c|cc|ccc|c|}
 \hline
 Feature & Start & End & SCs & R (au) & $\Delta$Long ($^\circ)$ & Dst$_\mathrm{min}$ (nT)\\
 \hline
{\bf SIR1} & 11/25 & 11/26  &  SolO$^*$, L1, STA & 0.80, 0.98, 0.97 & $-10.0$, 6.3 & $-90$\\
\hline
{\em Shock} & 11/29 & 11/29  & SolO &  0.84 & $-10.6$ & N/A\\
\hline 
{\bf CME1} & 11/30 & 12/03   & SolO, L1, STA & 0.85, 0.98, 0.97 & $-10.7$, 6.4 & $-108$\\
\hline
{\bf SIR2} & 12/03 & 12/04 &  SolO, L1, STA & 0.86, 0.98, 0.97 & $-11.0$, 6.5 & $-37$\\
\hline 
{\em CME} & 12/10 & 12/12   & SolO &  0.90 & $-12.1$ & N/A\\
\hline
{\em ST} & 12/12 & 12/12 & L1 & 0.98 & & $-23$\\
\hline 
SIR/CME? & 12/13 & 12/14 & SolO, L1 & 0.91 & $-12.4$ & $-78$\\
\hline 
CME2 & 12/15 & 12/16 & L1, STA & 0.98, 0.97 & 6.7 & $-32$\\
\hline
CME3 & 12/17 & 12/18 & L1$^*$, STA & 0.98, 0.97 & 6.7 & $-77$\\
\hline
{\bf SIR3} & 12/17 & 12/19 & SolO, L1, STA & 0.93, 0.98, 0.97 & $-13.8$, 6.7 & $-69$\\
\hline
    \end{tabular}\label{tab:summary}
\end{table}

\subsection{Coherence of IMF and Solar Wind Measurements Over the Three Spacecraft}

Hereafter, we use the term ``coherence'' to describe structures which are measured ``globally'' over the three spacecraft. As discussed above, all three SIRs are measured by all three spacecraft, although, at Solar Orbiter, SIR1 on November 25 is only associated with a moderate increase in speed and a relatively small compression, consistent with a forming SIR/HSS. This matches the more eastward location of Solar Orbiter and its smaller heliocentric distance. Of all the other transient structures, only CME1 on November 30 -- December 3 is measured by all three spacecraft. This includes in fact multiple features during this complex event as further discussed below. CME2 and CME3 are only measured by two spacecraft, a clear CME is only measured on December 10 by Solar Orbiter and the origin of two other structures (ST and SIR/CME? indicated as SH in Figure~\ref{fig:Wind_first}) are harder to identify. Table~\ref{tab:summary} summarizes the spacecraft position and the measurements of all of these features. Features in bold font (SIR1--3, CME1) are measured at all three spacecraft, while features in italics (Shock, CME, ST) are only measured by one of the three spacecraft.

As discussed above, there are eight instances when the IMF reaches above 10~nT at L1. Five of these are associated with at least a moderate geomagnetic storm (CME1 caused an intense geomagnetic storm), as summarized in the last column of Table~\ref{tab:summary}. Some of the transients resulting in storms with Dst peak below $-75$~nT are only observed by two of the three spacecraft: on December 13, by Solar Orbiter and L1 but not by STEREO-A;  on December 17 measured by L1 and STEREO-A but not by Solar Orbiter. This highlights that, over a period of about four weeks, with three spacecraft within  22$^\circ$ in longitude from each other around the Sun-Earth line, only SIRs and one CME are measured by the three spacecraft, while six other transients are measured by only one or two of the three spacecraft. This confirms more general findings by \citet{Weiler:2026} and \citet{Banu:2025} but highlights that such differences even occur during a single month-long time period when the spacecraft locations vary only moderately.

\subsection{``Coherent'' Structure: Analysis of the November 30--December 3 Time Period}\label{sec:CME1}

\begin{figure}[!htb]
\centering
\includegraphics[width=0.78\textwidth]{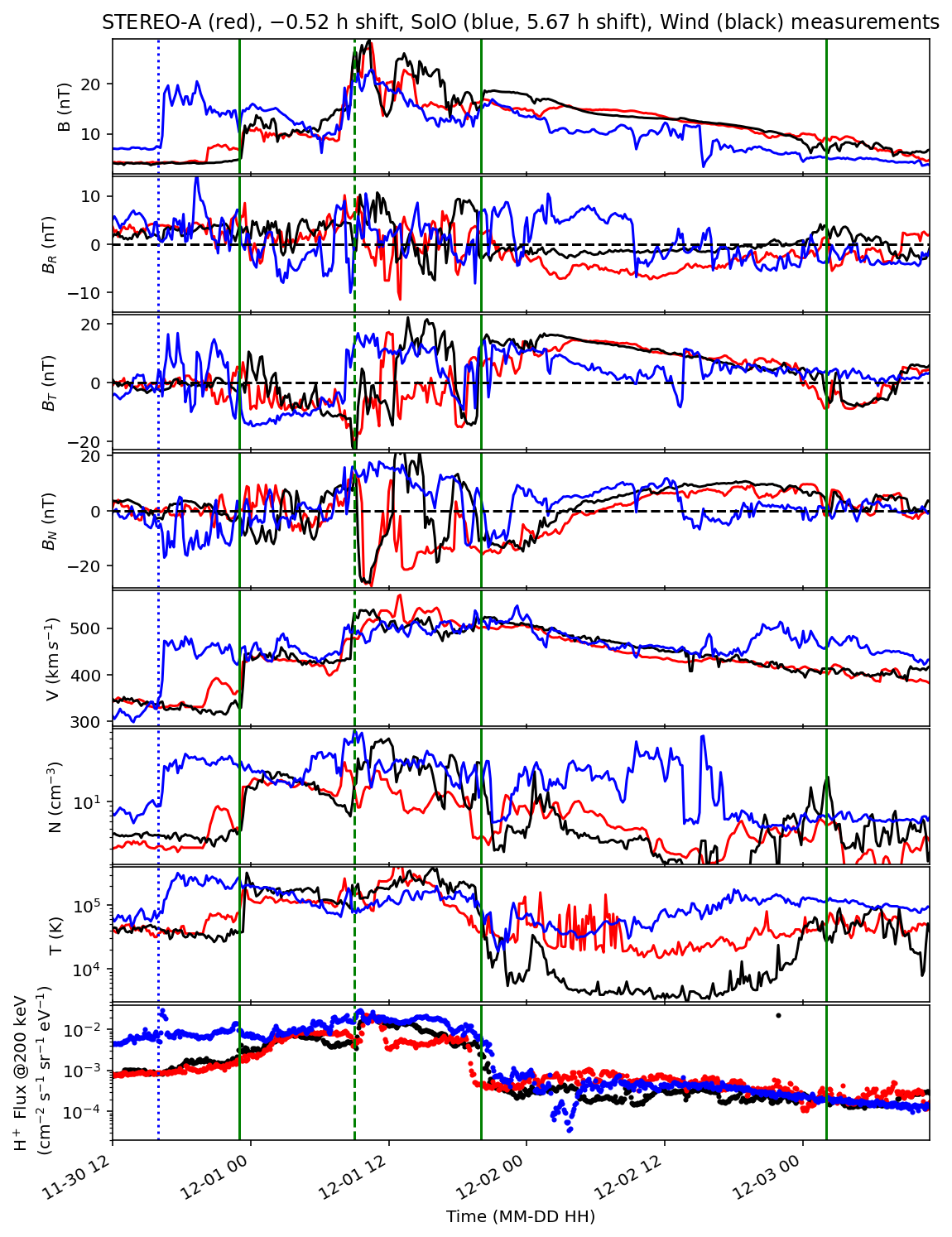}
\caption{Overview of the November 30--December 3 time period, as measured by {\it Wind} (black) at L1, STEREO-A (red) and Solar Orbiter (blue). The panels show from top to bottom, the IMF strength, the $R, T, N$ components of the IMF, the solar wind speed, the proton density and temperature and the flux of protons of energy of 200 keV. 10-min data (after time-shifting) is plotted, except for the energetic particle data which have 5-min resolution. The vertical lines shows from left to right, the CME-driven shock at Solar Orbiter (dotted blue), the CME-driven shock at STEREO-A and L1, the discontinuity in the sheath (dashed), the beginning of the ME, and the end of the ME. } 
\label{fig:CME1} 
\end{figure}

We focus on the period around CME1 as an example of a time period where the three spacecraft observed similar signatures over more than 16$^\circ$ in longitude near 1~au, corresponding to $\sim$0.3~au in arclength. The coronal origin and {\it in situ} signatures of this complex event have been studied by \citet{Temmer:2025} and \citet{Wood:2025}. We therefore only focus on two additional aspects not discussed in detail in those past works: the magnetic cloud nature of the ejecta and the time delay between the three spacecraft for various features within the CME and associated ESP event.
While it is the result of the interaction of two (or three) CMEs, we refer to this event as CME1. 
Figure~\ref{fig:CME1} shows the detailed observations by the three spacecraft with a time shifting that aligns the discontinuity within the sheath (dashed green line) and approximately aligns the beginning of the ME. Hereafter, for easy comparison to the Figure, all the listed times are shifted to L1. 

At STEREO-A and L1, the shock compresses the IMF to 11 nT (factor of 1.6 at STEREO-A and 2.5 at {\it Wind}), and to about 18~nT (factor of 2.5) at Solar Orbiter. The density compression ratio is similar at all three spacecraft: $\sim$ 2.5 at {\it Wind}, $\sim$ 2.7 at Solar Orbiter and $\sim$ 2.9 at STEREO-A with significantly higher densities at Solar Orbiter overall. Solar Orbiter and {\it Wind} measure a spike in the energetic particle fluxes in vicinity of the shock, followed by a gradual increase at all three spacecraft. Solar Orbiter has a significantly higher particle background level before the arrival of the CME-driven shock, consistent with a previous shock arriving on November 29 and which is only measured at Solar Orbiter. 

The sheath is complex and contains an embedded CME, similar to the shocked CMEs of \citet{Lugaz:2015a} and \citet{Shen:2018} or CME-in-sheath of \citet{Liu:2020}. At the discontinuity within the sheath (green dashed line), there is a doubling of the magnetic field strength, an increase of the velocity from 400--430~km\,s$^{-1}$ to 500--530~km\,s$^{-1}$ and the start of a more coherent rotation of the magnetic field vector at each spacecraft. This period also starts with a strong southern $B_N$ period occurring at both STEREO-A and {\it Wind}, but the magnetic field vector orientation differs for the rest of the sheath between all three spacecraft. There is also a significant density increase in the second half of the sheath, although all density discontinuities do not occur at the same time over all spacecraft. Lastly, the sheath is significantly longer at Solar Orbiter than at STEREO-A and L1: 28.5 hours at Solar Orbiter, 20.5 hours at L1 and 19.5 hours at STEREO-A. These durations are closer to that of CMEs ($\sim$ 30 hours at 1~au) than that typical of CME-driven sheath ($\sim$ 8--10 hours at 1~au), further confirming that a ME is embedded inside the sheath region. 

At all three spacecraft, the end of the sheath (i.e. the start of the ME) corresponds to a rotation of the magnetic field to a $B_T>0, B_N <0$ direction, a decrease in the proton density and temperature and a drop by a factor of 50 of the suprathermal proton flux. 
All three spacecraft clearly measure the same ME with $B_T >0$ and a rotation of $B_N$ from negative to positive during the magnetic ejecta. The magnetic field has a significant decrease from its front to its back: $\sim$ 2.3 at {\it Wind},  $\sim$ 1.7 at STEREO-A and $\sim$ 2.5 at Solar Orbiter, consistent with the clear expansion speed of 60~km\,s$^{-1}$ at all spacecraft but also with a likely contribution of aging \citep[]{Regnault:2024a}. The magnetic field strength inside the ME is weakest at Solar Orbiter (although it is closest to the Sun), and the magnetic field vector has a much less smooth variation, with only a short period with $B_N<0$ at the beginning of the ME and a 12-hour period with $B_N \sim 0$ in the second half of the ME. The proton density and temperature are low at {\it Wind}, slightly lower than typical at STEREO-A and elevated at Solar Orbiter. This is consistent with non-magnetic cloud signatures at Solar Orbiter, and this is further discussed in Section~\ref{sec:discussion}. 

\begin{figure}[!b]
\centering
\includegraphics[width=0.78\textwidth]{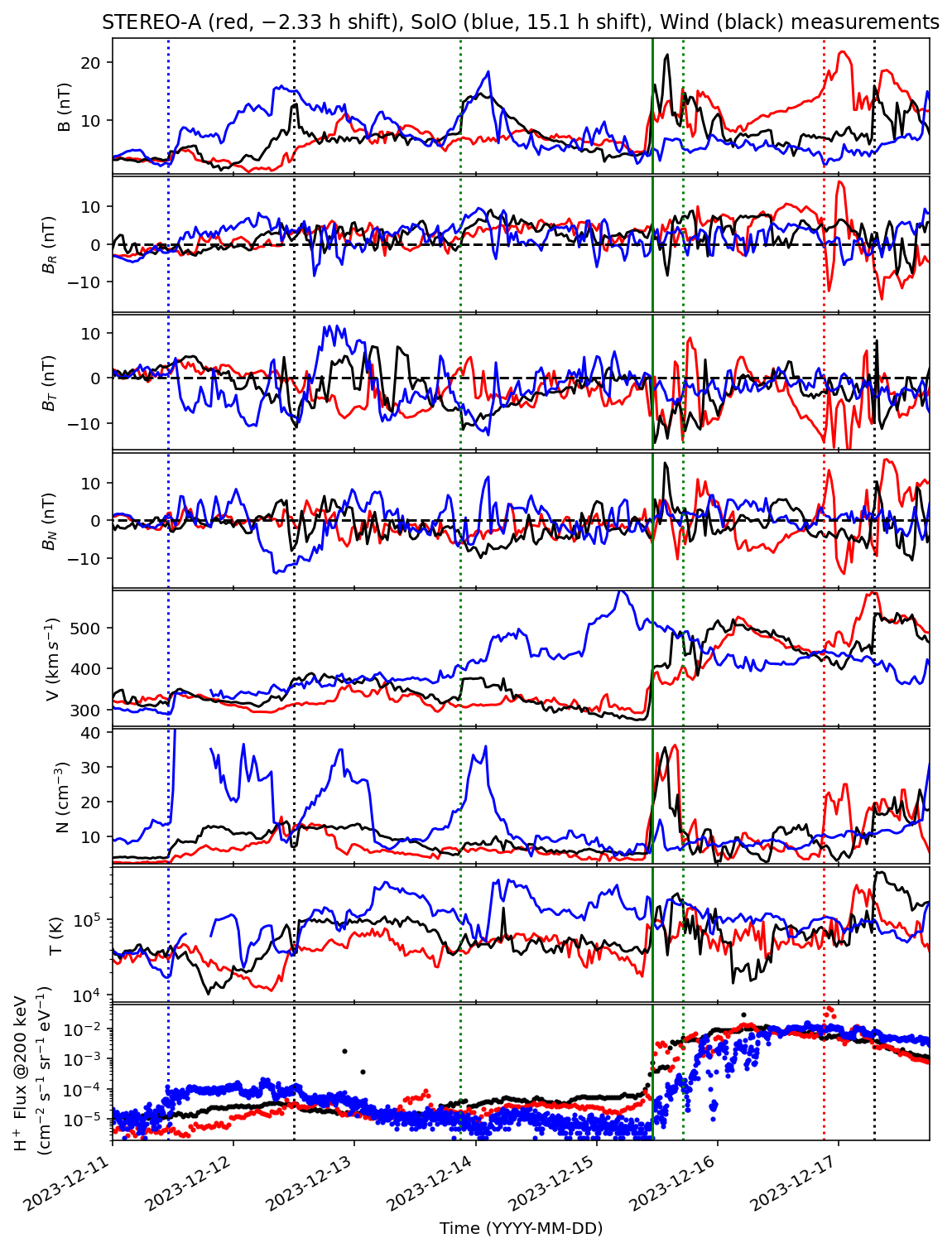}
\caption{Same as Figure~\ref{fig:CME1} but for December 11--17. The vertical lines shows from left to right, the shock measured at Solar Orbiter (blue dotted), the potential ST measured at {\it Wind} (black dotted), a potential small SIR measured by Solar Orbiter and {\it Wind} (green dotted), the shock associated with CME2 measured at {\it Wind} and STEREO-A (green), the end of the sheath of CME2 (green dotted) and the shock associated with CME3 at STEREO-A (red dotted) and {\it Wind} (black dotted).} 
\label{fig:CME2} 
\end{figure}

\subsection{``Incoherent'' Structures: Analysis of the December 11--17 Time Period}\label{sec:CME2}

To further highlight how the time period around December 1--3 is unusual, we turn our attention to the time period around December 11--17, when Solar Orbiter was about 2$^\circ$ farther east from the Sun-Earth line (11.5$^\circ$--12.5$^\circ$) but also closer in heliocentric distance (at a distance of 0.90--0.92~au). Figure~\ref{fig:CME2} shows the data for this time period, 
%
%
and illustrates that there is little correspondence between what the three spacecraft measured. The clearest ME during this time period is measured at Solar Orbiter on December 11--12 with $|B|$ reaching 16~nT and $B_N$ reaching $-13.5$~nT with a period of over 17 hours with $B_N<0$. This is preceded by the shock on December 11 marked by the blue dotted line. While Solar Orbiter is less than 12$^\circ$ east of the Sun-Earth line during this time, no CME is measured at {\it Wind} nor any significant period of steady strong magnetic field at either {\it Wind} or STEREO-A during this time. 
Additionally, there is a potential small transient on December 12 at {\it Wind} associated with non-radial magnetic fields and a small increase in velocity (first dotted black line). Due to the complexity of the time period, it is impossible to ascertain whether or not the CME measured at Solar Orbiter corresponds to the small transient at {\it Wind}.

At the first green dotted line (on December 14),  there is an increase in the magnetic field strength at Solar Orbiter that may be associated with a small SIR as there are simultaneous increases in density and magnetic field strength and as it occurs just before an increase in the solar wind speed from 400~km\,s$^{-1}$ to  500~km\,s$^{-1}$. At the ``same'' time (when timeshifting by 15 hours)  there is a ``driverless'' shock measured at {\it Wind} but no similar increase in speed or density as at Solar Orbiter. This may or may not be the same event at both spacecraft. At {\it Wind}, there is a period of elevated $B_N <0$ just after the shock that is not measured at Solar Orbiter. 

A shock is measured by both {\it Wind} and STEREO-A on December 15 (solid green line), which is driven by CME2. 
Following a period of six hours with very high density and elevated temperature, there is a decrease in density and some signatures of large-scale rotation of the magnetic field vector at STEREO-A (from $B_N>0$ to $B_N<0$) but with relatively elevated radial magnetic field. There is no signature of a ME at Solar Orbiter, whereas {\it Wind} measures a structure with complex magnetic fields primarily in the radial direction. There is a multi-step increase in the suprathermal proton flux at Solar Orbiter. 
The velocity and density profiles are relatively similar during CME2 at STEREO-A and L1, with a clear dense sheath region. The ME has low proton density and an increasing velocity during its first part  followed by a more classical decrease with time in the second half. 

There is a lot of flaring activity (C-class flares) from an active region around N10W20 on December 11--13. With STEREO-A only 6.5$^\circ$ from the Sun-Earth line, no WISPR data and no clear halo CME in LASCO during this time, it is impossible to determine with certainty which eruption caused the shock and ME at STEREO-A and {\it Wind}. One option is the faint partial halo first visible in LASCO on December 13 at 00:00, which would correspond to a 60-hour transit time. However, we hypothesize that one of the faint eruptions from this active region causes CME2. A source region west of the Sun-Earth line is consistent with the more direct hit at STEREO-A and lack of impact at Solar Orbiter.

Lastly, STEREO-A measures a shock about 8 hours before {\it Wind} measures one on December 16--17 (dotted red and black lines). Following the shock, STEREO-A measures some large-scale rotations of the magnetic field vector which may correspond to a compressed ME. The conditions upstream of the shock at STEREO-A include much stronger IMF and lower density than at {\it Wind}, due to the clearer CME2 ejecta. The shock associated with CME3 may therefore propagate faster as discussed for example in \citet{Lugaz:2005b}. We leave the analysis of this time period to a future follow-up study. 

Overall, this time period occurring about a week after the end of the period discussed in the previous section, when the three spacecraft positions are still relatively similar, shows an example of multiple shocks, a small transient, CMEs and corotating structures that are only measured at one of the three spacecraft. This intricate scenario highlights the need for more in-depth analyses of multi-spacecraft measurements, focusing both on cases where there are and those when there are no similarities to learn about the near-Earth heliosphere.

\section{Time Shifting}\label{sec:time}

As has been mentioned several times, a factor that complicates the analysis of these time periods is to determine the necessary timeshift between the measurements from the various pairs among the three spacecraft. A single timeshift that works best for all structures measured by two spacecraft does not exist. Here, we first determine the best timeshift for various parameters for several time periods, discuss the consequence for the tilt of shock fronts and then how it will affect space weather forecasting with future sub-L1 monitors, such as HENON \citep[]{Cicalo:2025}, MIIST \citep[]{Lugaz:2024b} or ESA/SHIELD.

\subsection{Timeshift For Radially Propagating Structures}
We first turn our attention to the CMEs, for which two theoretical timeshifts are those given by Equations~\ref{eq:radial} and ~\ref{eq:OMNI}. Table~\ref{tab:Deltat} shows the measured time delay between the arrival at a spacecraft pair, the values from radial propagation and the value of $n$ needed in equation~\ref{eq:OMNI} to match the measured time delay. Critically, while STEREO-A is upstream of L1 during this time period, the shocks associated with CME1 and CME2 impact L1 before STEREO-A. This is consistent with the discussion in \citet{Weiler:2026} and confirms a potential slight tilt of the CME front in the direction of the Parker spiral. A value of $n$ of 0.1--0.25 would correspond to a tilt of 5--12$^\circ$ of the CME front towards the west. This negative delay is only found for the shocks: the MEs associated with CME1 and CME2 arrive at STEREO-A before L1, as expected from radial propagation, indicating that the tilt affects the shocks but not the ejecta (further discussed in Section~\ref{sec:discussion}). 
For Solar Orbiter, radial propagation without accounting for the separation in longitude is the best approximation. 

\begin{table}[htbp]
    \caption{``Propagation'' time of specific features between two spacecraft and comparison with the calculated propagation time assuming no influence of the difference in longitude. The last two column shows the value of $n$ in Equation~\ref{eq:OMNI} to match the arrival time and the associated tilt angle of the front with respect to the radial direction. Pairs and $\Delta t$ are listed with the spacecraft closer to the Sun first.}
    \small
    \centering
    \begin{tabular}{|c|c|c|c|c|c|}
\hline
Feature & S/C & Meas.\ $\Delta$t (h) & Rad.\ Prop.\ $\Delta$t (h) & $n$ & $\alpha (^\circ)$\\
\hline
CME1 Shock & SolO--L1 & 12.6 & 12.1$\pm 0.5$ & 0.04 & 2 \\
CME1 Shock & STA--L1 & $-0.48$ & 0.9$\pm 0.05$ & 0.17 & 8\\
CME2 Shock &  STA--L1 & $-1.45$ & 0.85$\pm 0.05$ & 0.25 & 11\\
\hline
CME1 Disc.\ & SolO--L1 & 6.4 & 10.9$\pm 0.5$ & $-0.28$ & $-16$\\
CME1 Disc.\ & STA--L1 & 0.43 & 0.8$\pm 0.1$ & 0.05 & 3\\
\hline
CME1 ME & SolO--L1 & 4.2 & 11.2$\pm 0.5$ & $-0.44$ & $-24$\\
CME1 ME & STA--L1 & 0.42 & 0.8$\pm 0.1$ & 0.05 & 3\\
CME2 ME & STA--L1 & 2.83 & 0.75$\pm 0.1$ & $-0.23$ & $-11$\\
\hline
\end{tabular}\label{tab:Deltat}
\end{table}

\subsection{Timeshift For Corotating Structures}

Table~\ref{tab:Deltat_corot} shows the measured time difference, the expectation from ``pure'' corotation (Equation~\ref{eq:corot}) and from corotation taking into consideration the separation in heliocentric distance (Equation~\ref{eq:rad_corot}) for SIR1 and SIR2. Critically, while STEREO-A is west of the Sun-Earth line during this time period, SIR1 impacts STEREO-A before L1. The time delay between the impact of SIR1 at Solar Orbiter and L1 is similarly much smaller than expected. This time delay corresponds to the peak in magnetic field strength and dynamic pressure, which are co-temporal. SIR1 at Solar Orbiter is not as clear as at the other two spacecraft: there are three peaks in dynamic pressure over a period of $\sim$ 30 hours and the speed profile is relatively flat. The time chosen corresponds however to the clear peak in magnetic field which coincides with the second (and largest) of the peaks in dynamic pressure. For SIR2, the peaks in dynamic pressure and magnetic field do not coincide. The timeshifts for the dynamic pressure are close to those obtained from Equation~\ref{eq:rad_corot} but those for the magnetic field strength are closer to those obtained from radial propagation. This indicates that different features of the SIRs do not propagate in the same fashion and that for observers combining moderate differences in heliocentric distances and longitude, the time delay is complex. Tilt in/out of the ecliptic may account for some of the differences but it cannot explain the differences in delay between magnetic and plasma features observed in SIR2.

\begin{table}[htbp]
    \caption{``Propagation'' time of specific ``corotating'' features between two spacecraft and comparison with the calculated propagation time.  Pairs and $\Delta t$ are listed in the order expected from corotation (eastern spacecraft first)}.
    \footnotesize
    \centering
    \begin{tabular}{|c|c|c|c|c|c|}
\hline
Feature & S/C & Meas.\ $\Delta$t (h) & Eq.\ 2 Corot.\ $\Delta$t (h) & Eq.\ 3  $\Delta$t (h)   & Radial Prop.\ $\Delta$t (h)\\
\hline
SIR1  & SolO--L1 & 7.5 & 18.8$\pm 1.5$ & 34$\pm 2.5$ & 14.5 $\pm 1$ \\
SIR1  & L1--STA & $-0.13$ & 11.4$\pm 0.8$ & 10.4$\pm 1$ & $-0.95 \pm 0.1$\\
\hline
SIR2 (Pdyn) & SolO--L1 & 33.33 & 20$\pm 2$ & 29$\pm 2$ & 9.5 $\pm 1$ \\
SIR2 ($|B|$) & SolO--L1 & 8.5 & 20$\pm 2$ & 29$\pm 2$ & 9.5 $\pm 1$ \\
SIR2 (Pdyn) & L1--STA & 15.67 & 11.7$\pm 1$ & 10.5$\pm 1$ & $-0.8 \pm 0.1$ \\
SIR2 ($|B|$) & L1--STA & 3.25 & 11.7$\pm 0.8$ & 10.5$\pm 1$ & $-0.8 \pm 0.1$ \\
\hline
\end{tabular}\label{tab:Deltat_corot}
\end{table}

\subsection{Best Timeshifts for the Entire Time Period}
As shown in Tables~\ref{tab:Deltat} and \ref{tab:Deltat_corot}, the time shift necessary to align structures varies greatly, even as is clear from CME1, between measurements of the same CME event. A key driving point of sub-L1 monitors is to be used for space weather forecasting \citep[]{StCyr:2000b,Lugaz:2025}. Solar Orbiter measures the solar wind and IMF 4--34 hours before it impacts L1 during this time period. However, contrary to L1, radially and corotating structures do take very different times to propagate from the upstream monitor to Earth. Adjusting the timeshift in real time by identifying if the structure is corotating or radially propagating is not currently feasible and is therefore, a key shortcoming (so far) of sub-L1 monitors. Therefore, in this section, we discuss using a single timeshift for the entire time period. 

Figures~\ref{fig:Wind_first} and \ref{fig:SolO_first} show the results for the best timeshift for maximizing the correlation in the magnetic field strength. A different timeshift can be obtained by maximizing the velocity, or dynamic pressure instead. We perform this analysis and results are shown in Table~\ref{tab:timeshift}. The analysis is not performed for $B_z$ because the correlation between the two-spacecraft measurements using 1-minute data is very weak (best correlation of $<0.3$ as compared to 0.6--0.9 for the other parameters).

\begin{table}[htbp]
    \caption{Best single timeshift for the entire time period 11/24 -- 12/21 using different techniques, namely maximizing the correlation between various components or minimizing the RMS difference. The last rows correspond to the value for the entire time period based on the average solar wind speed during this time and the average spacecraft position. }
    \footnotesize
    \centering
    \begin{tabular}{|c|c|c|}
\hline
Method & Spacecraft & Timeshift (h)\\
\hline
\multicolumn{3}{|c|}{{\bf Correlation}}\\
\hline
$|B|$ & SolO-L1 & 15.2h \\
$|B|$& STA-L1 & $-0.87$h \\
\hline
$|V|$ & SolO-L1 & 12.15h \\
$|V|$ & STA-L1 & $-6.93$h \\
\hline
Pdyn & SolO-L1 & 8.17h \\
Pdyn & STA-L1 & $-0.75$h \\
\hline
\multicolumn{3}{|c|}{{\bf RMSE}}\\
\hline
$|B|$ & SolO-L1 & 15.2h \\
$|B|$& STA-L1 & $-0.87$h \\
\hline
$|V|$ & SolO-L1 & 13.9h \\
$|V|$ & STA-L1 & $-6.93$h \\
\hline
Pdyn & SolO-L1 & 8.05h \\
Pdyn & STA-L1 & $-0.067$h \\
\hline
\multicolumn{3}{|c|}{{\bf Equation~\ref{eq:OMNI}, $V = 440$}~km\,s$^{-1}$}\\
\hline
$n = 0$ & SolO-L1 & 10.3h \\
$n = 0$ & STA-L1 & 0.81h \\
\hline
$n = 0.2$ & SolO-L1 & 13.3h\\
$n = 0.2$ & STA-L1 & $-0.98$h \\
\hline
$n = 0.5$ & SolO-L1 & 18.2h\\
$n = 0.5$ & STA-L1 & $-3.9$h\\
\hline
\end{tabular}\label{tab:timeshift}
\end{table}

Note that, for STEREO-A vs.\ L1, those best timeshifts do not change by adjusting the boundaries of the period under consideration by 1--2 days at either the beginning or the end. For Solar Orbiter vs.\ L1, changing the time period under consideration by 1--2 days does modify the best timeshift for the IMF strength and dynamic pressure only by 0--5 minutes. However, removing 1 or 2 days at the end of the time period changes the best time shift based on the velocity for Solar Orbiter to 20.25~h (RMSE) or 26.4--26.8~h (correlation). Removing 1--2 days at the start of the period does only change the best timeshift based on the velocity by 0--12 minutes. Overall, this indicates that those best timeshifts do not depend on the exact boundaries chosen for the time series being analyzed, except for the velocity between Solar Orbiter and L1.

We start by two observations: (i) the best timeshift for a given parameter is mostly independent of using a maximization of the correlation or minimization of the RMSE (for five of the six parameter-spacecraft pairs analyzed), (ii) the best timeshift, however, depends significantly on which parameter is the one considered. As is clear from the calculation of the radial propagation shown in Tables~\ref{tab:Deltat} and \ref{tab:Deltat_corot}, the best timeshift is in-between the corotation and radial propagation for $|B|$ and close to the radial propagation for the dynamic pressure. Using Equation~\ref{eq:OMNI} and the average distance and separation of this time period between Solar Orbiter and L1 on one hand and STEREO-A and L1 on the other, a value of $n=0.2$ is close to the best timeshift for the IMF strength. It explains both the negative timeshift for STEREO-A and the longer timeshift for Solar Orbiter than what is expected from radial propagation. This corresponds to a front that is tilted by $\sim 9^\circ$ towards the west in the direction of the Parker spiral and it is further discussed in the next section. 

\section{Discussion}\label{sec:discussion}

\subsection{Origin of CME1 and Consequences Related to CME Coherence}

We turn back our attention to CME1 on November 30-December 2. Consistent with the analysis of \citet{Temmer:2025} and \citet{Wood:2025}, we consider that the shock on November 30 is associated with a first eruption, which is propagating slightly east of the Sun-Earth line and therefore impacts Solar Orbiter more heads-on than STEREO-A or L1. The discontinuity and the following ME is driven by the second CME, which is more disk-centered (as seen from Earth) and therefore impacted Solar Orbiter the farthest from its apex. Those coronal signatures are identified in both \citet{Temmer:2025} and \citet{Wood:2025} and are not discussed further here. Instead, we focus on the consequence in the {\it in situ} measurements.

This scenario is consistent with the fact that the ME at Solar Orbiter has less coherent large-scale rotations of the magnetic field vector, lower magnetic field strength and also significantly higher density and temperature, corresponding to the expectations of a ME impacting the spacecraft farther away from its nose. Nonetheless, this remains a relatively clear ME at Solar Orbiter, which would potentially be classified as MC-like. The ME has clear low-inclined signatures {\it in situ} and also remotely \citep[]{Wood:2025}. However, only 10$^\circ$ east of the Sun-Earth line, at the location of Solar Orbiter, signatures that deviate from the simplest MC are measured. This indicates that clear MC signatures may be ``concentrated'' in a narrow region of about $\pm$ 8--10$^\circ$ corresponding to an arclength of  0.25--0.35~au. At the lower limit, this would mean that the MC signatures are limited to an area of circular cross section since the CME radial size is $\sim$ 0.2--0.25~au. This could also be associated with erosion occurring during the CME propagation as discussed for example in \citet{Farrugia:2023} and \citet{Pal:2026}.


Overall, this paints a relatively complex picture of coherence, with some similarities to the 2023 April 23 CME as described in \citet{Lugaz:2026}. The three spacecraft observe overall the same structure, even though it is due to the complex interaction of two CMEs: a shock wave, a complex sheath with a ME embedded inside the sheath, followed by a ME/MC. Additionally, the maximum speed and speed profile of the structure are similar over the 17$^\circ$ covered by the three spacecraft. This shows that both the ``nature'' of the {\it in situ measurements} and some of the properties (speed here) are global on scales of 0.28~au. However, the ejecta has all the characteristics of a MC at {\it Wind} and STEREO-A but it lacks low proton density and temperature, as well as smooth magnetic field vector, at Solar Orbiter. At the former two spacecraft, the MC maximum magnetic field is larger than that in the sheath just downstream of the shock, whereas at the latter, it is lower. The ME within the sheath has well organized magnetic field at Solar Orbiter but complex variations at {\it Wind} and STEREO-A with the magnetic field vector being sometimes close to 180$^\circ$ apart.  Therefore, some properties (here, magnetic cloud nature of the ejecta, proton density and temperature) are more ``incoherent'' or ``local''.

\subsection{Westward Tilt of CME-Driven Shock Fronts}
The results from Section~\ref{sec:time} indicate that the OMNI formula does a decent job at capturing the entire time period for a value of $n \sim 0.2$, corresponding to a tilt of $\sim 10^\circ$ in the direction of the Parker spiral (see discussion in the Appendix). This does not just come from averaging the time delays from radially propagating and corotating structures, as some tilt or deformation of the shock front must exist to explain the negative time delay between STEREO-A and L1 for the shocks driven by CME1 and CME2. Note that this negative time delay is not visible in the arrival times of the MEs themselves but only in the CME-driven shocks (see Table~\ref{tab:Deltat}).  Note that reaching this conclusion requires measurements on both sides of the Sun-Earth line: with STEREO-A and L1 only, the negative delay could equally result from a deflection of the CME or a local deformation of the shock. A deflection would affect the arrival times of the shock and of the ME in a similar way, and a local deformation is unlikely to produce the same delay for two different CMEs. In fact, this finding is consistent with a tilt in the western direction due to their interaction with the Parker spiral, as first proposed by \citet{Gosling:1987b}. Their Figure~5 captures the proposed situation. Because the MEs do not propagate directly into the corotating solar wind but are enclosed by the sheath field, they do not experience this tilt. 
This result is also consistent with the findings of \citet{Weiler:2026} that a value of $n=0.2$ is best to explain the STEREO-A-L1 propagation for CMEs. This was based on about twenty pairs of CMEs measured by the two spacecraft. 

Other explanations for the time delay are possible, first a deformation or more complex shape to the CME front. It is, in fact, almost certain that the CME-driven shock fronts are not circular with a radius of curvature of 1~au at 1~au as is assumed here. On small scales, significant wiggles have been reported \citep[]{Neugebauer:2005,Koval:2010}, while remote-sensing and large-scale numerical simulations capture complex deformations \citep[e.g., see][]{Manchester:2004b,Byrne:2010,Savani:2010, Temmer:2014, Zhuang:2025, Niemela:2026}. Based purely on {\it in situ} measurements, it is only possible to investigate these complex shapes on the small scales where spacecraft at L1 and near Earth (MMS, THEMIS) provide adequate measurements. On larger scales, a first approximation would be to consider a smaller radius of curvature, consistent with statistical studies \citep[]{Janvier:2015}. Such a model would result in a dependence of the time delays with the spacecraft distance from the CME nose. It cannot explain an east/west asymmetry as is found here, which is most logically explained by an effect of corotation. A smaller radius of curvature would increase the effects of the tilt for spacecraft west of the CME nose and decrease it for spacecraft east of the CME nose. It may explain why the untilted circular front approximation works well for the Solar Orbiter-L1 time delay for the shock driven by CME1: the effects of tilt and smaller radius of curvature compensate each other (see bottom of Figure~\ref{fig:appendix}). 

\subsection{Consequences of Timeshifts for Forecasting Conditions at Earth from Sub-L1 Monitors}

Both STEREO-A and Solar Orbiter are sunward of L1 during this time period. However, the two clearest CME-driven shocks are measured at STEREO-A {\em after} they impact L1, illustrating that STEREO-A measurements could not be used for space weather forecasting, as discussed previously in \citet{Weiler:2026}. In fact, the value of $n=0.2$ found in these two studies has drastic consequences for sub-L1 monitoring off the Sun-Earth line, as will be the case with any mission on a distant retrograde orbit \citep[see][]{StCyr:2000b,Lugaz:2024b}. While Equation~\ref{eq:OMNI_new} is not linear with separations, for small angles ($\lesssim 20^\circ$) and $n=0.2$, each degree of longitudinal separation with the Sun-Earth line is approximately equivalent to 0.003~au larger (resp.\ smaller) upstream distance for sub-L1 monitors east (resp.\ west) of the Sun-Earth line. 

For a monitor 0.06~au sunward of Earth \citep[similar to the configuration proposed in][]{Lugaz:2024b}, this means that being located 10$^\circ$ east or west of the Sun-Earth line increases or decreases the effective monitor distance by 0.003 au$/^\circ \times \pm 10^\circ$ or 50\%. Therefore, a monitor at $\pm 10^\circ$ shall have an increase or decrease of the actual lead time by 50\% as compared to the expected one. The correction does not depend on the sub-L1 monitor heliocentric distance; therefore, for a spacecraft 0.12~au sunward of Earth, it is only an effect of $\pm 25$\% for separations of $\pm 10^\circ$. DROs always have an approximately constant ratio of maximum longitudinal separation to maximum difference in heliocentric distance with Earth (of 2:1), this effect cannot easily be mitigated by modifying the orbit. However, it does not affect the ability of constellations of spacecraft on DROs to provide advanced warning of incoming solar wind streams. For a constellation of four or more spacecraft on a DRO, the spacecraft providing the most improvement in lead time may not be the one at the smallest heliocentric distance. There could also be configurations where a spacecraft to the east of the Sun-Earth line gives more advanced warning, but another spacecraft to the west of the Sun-Earth line gives more accurate measurements. This can be thought of, for example, as a situation where STEREO-A would have been at a heliocentric distance of 0.94--0.95 au with Solar Orbiter where it is for the current study. Further work is clearly needed to determine how best to forecast conditions from these situations with multiple upstream monitors, with the potential for data assimilation and development of new methods. 

We finish by noting that many of the magnetic field enhancements associated with corotating structures are found to propagate from Solar Orbiter to L1 and from L1 to STEREO-A with a time delay close to the expected radial propagation time (see Table~\ref{tab:Deltat_corot}). In general, for sub-L1 monitors off the Sun-Earth line, the time delay for SIRs and CMEs is expected to differ, and we find that for this time period, a constant value of $n=0.2$ in Equation~\ref{eq:OMNI} (or $\alpha = 10^\circ$ in Equation~\ref{eq:OMNI_new}) is optimal to capture magnetic field enhancements independent of their origin.  Because the MEs do not appear to be tilted, the optimal timeshift for CME-driven shocks may also differ from that for the MEs, which typically drive the strongest geomagnetic storms.

\section{Summary and Conclusions}\label{sec:conclusion}

Over a period of four weeks in November--December 2023, Solar Orbiter and STEREO-A are both sunward of L1 and with longitudinal separations of 6--12$^\circ$, providing a unique opportunity to investigate 3-spacecraft measurements of CMEs and SIRs and to test the ability of such sub-L1 spacecraft to provide advanced warning of the conditions that will impact L1. A complex CME-CME interaction event \citep[also studied in][among others]{Temmer:2025,Wood:2025} is measured by all three spacecraft confirming the global ``coherent'' nature of these events, even for complex interactions. However, three other CMEs during this time period are only measured by one or two of the three spacecraft, indicating that even at separations of 10$^\circ$--12$^\circ$, multi-spacecraft measurements are not guaranteed, confirming past studies by \citet{Banu:2025}. Additionally, the December 1 CME event is associated with a magnetic cloud at STEREO-A and L1 but not at Solar Orbiter, where the magnetic ejecta has elevated temperature and densities and more complex rotations in the magnetic field vector. This indicates that the well-organized plasma and magnetic field may only be present in a small circular region of $\sim 0.2$--0.3~au in diameter. 

The time difference between different features measured by Solar Orbiter, STEREO-A and L1 varies drastically even within the same CME. For the two best observed CMEs, STEREO-A about 0.01~au sunward of L1 is impacted by the CME-driven shocks 0.5--1.5 hours {\em after} L1, indicating that there is a significant deviation from a spherical front with high radius of curvature. We analyze the measurements of the three spacecraft as the tilt of the shock front by 5$^\circ$--10$^\circ$ near 1 au in the direction of the Parker spiral, consistent with some ideas from several decades ago \citep[]{Gosling:1987b}. This is also consistent with the recent findings of \citet{Weiler:2026} for about twenty CMEs measured jointly by STEREO-A and L1. Magnetic enhancements associated with SIRs are found to have time delays much closer to that of radially propagating structures than that of corotating structures, further complicating the investigation of this time period. 

Cubesat demonstrations \citep[HENON, see][]{Cicalo:2025}, future ESA missions \citep[SHIELD, see][]{Moestl:2026b} or proposed mission concepts \citep[]{StCyr:2000b,Lugaz:2024b} to provide multi-spacecraft upstream measurements of CMEs and SIRs rely on DROs, which venture significantly off the Sun-Earth line. Measurements from such missions are needed to confirm the present study.  A key result to be confirmed is the tilt of the CME shock front by 5$^\circ$--10$^\circ$ near 1 au.  A direct consequence of this tilt is that each degree in longitudinal separation from the Sun-Earth line is equivalent to 0.003~au in heliocentric distance added or removed from the upstream location, for east vs.\ west locations, affecting the expected gain in lead time from sub-L1 monitors off the Sun-Earth line. This result appears to only be valid for CME-driven shocks not the MEs that typically cause the main phase of geomagnetic storms. Additionally, for complex events, such as the 2024 May event associated with five interacting CMEs, STEREO-A about 12$^\circ$ west of the Sun-Earth line, measured the shock associated with the event more than 2 hours before L1 \citep[]{Weiler:2025}. Overall, this points towards the need for a dedicated statistical analysis of all MEs and CME-driven shocks measured by STEREO-A, Solar Orbiter and L1 near conjunctions to confirm this result.

\section*{Open Research Section}
All {\it in situ} measurements used in this research are publicly available through NASA SPDF. The {\it Wind}, Solar Orbiter and STEREO-A data were downloaded from CDAWeb.

\begin{acknowledgments}
N.~L., N.~A., B.~Z., S.~A.~B., A.~S.~F.D. and C.~J.~F. were funded by 80NSSC21K0463, 80NSSC22K0349, 80NSSC20K0700, 80NSSC23K1057, AGS-1954983, and AGS-2301382. 
\end{acknowledgments}

\appendix

\section{Derivation of OMNI-2 Formula in Spherical Geometry}
\label{sec:appendixA}

\setcounter{figure}{0}
\renewcommand{\thefigure}{A.\arabic{figure}}

The OMNI-2 formula as written in Equation~\ref{eq:OMNI} is derived for a planar shock geometry and is therefore appropriate for small $\Delta$y (or longitudinal separation) where this approximation is appropriate. For large longitudinal separations, the assumption of a planar shock shape does not hold, and a planar shock cannot be assumed to have the same tilt with respect to the GSE $x$ direction at the two spacecraft. An alternative formula can be derived using the simplest next geometry: a spherical shock front with a center initially at the Sun, similar to the Point-P geometry developed for heliospheric imaging \citep[]{Kahler:2007,THoward:2007}. 

\begin{figure}[!tb]
\centering
\includegraphics[width=0.49\textwidth]{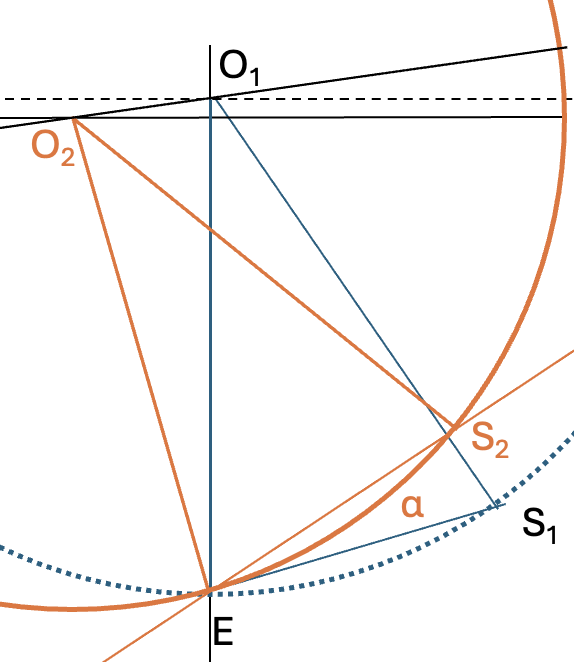}
\includegraphics[width=0.47\textwidth]{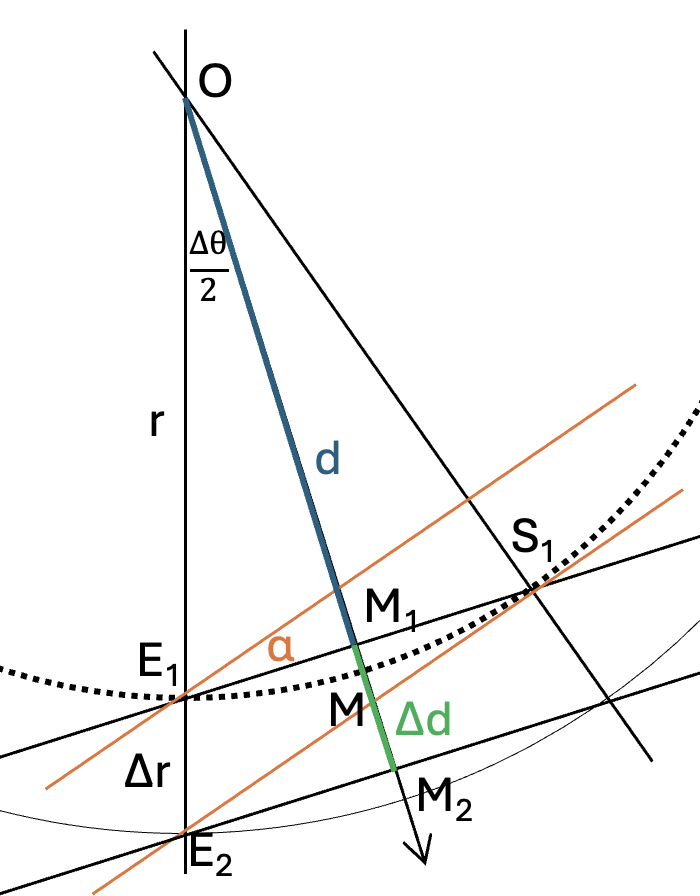}\\
\includegraphics[width=0.4\textwidth]{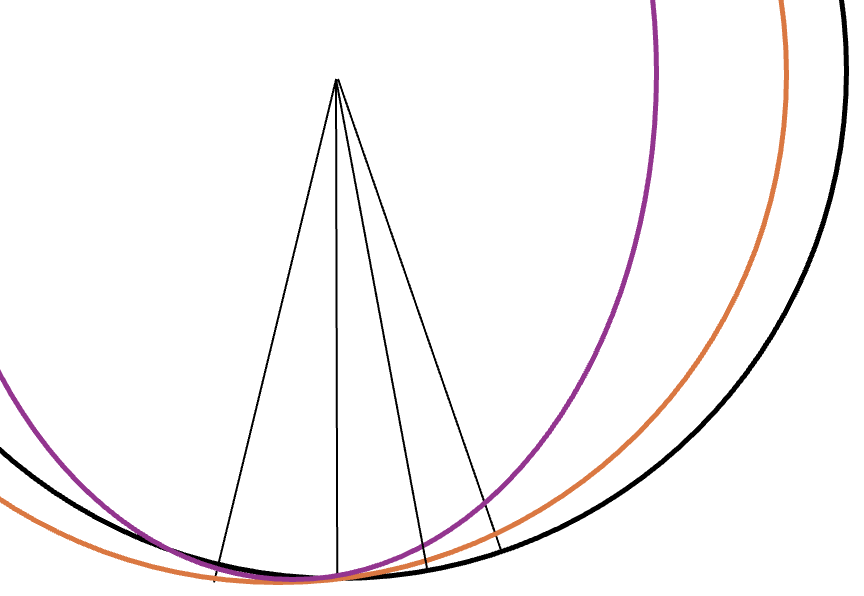}
\caption{Top left: Geometry corresponding to Equation~\ref{eq:OMNI_new} for a tilted circular front, as plotted in orange as compared to the non-tilted front in dotted blue. Top right: Geometry to derive  Equation~\ref{eq:OMNI_new}. The dotted circle is the original, non-tilted solution, and the front is tilted by an angle $\alpha$, as indicated by the orange line. For the front to impact $S_1$, it must have traveled from $E_1$ to $E_2$, resulting in an extra distance $\Delta r$. Note that in the plot $\alpha = 16^\circ$ and $\Delta \theta = 35^\circ$, both larger than typical values, for better readability.
Bottom: In addition to a tilted front (orange) as compared to the non-tilted one (black), a tilted front with a smaller radius of curvature is plotted in purple, emphasizing that it would increase the effect west of the CME nose but decrease it east of it.}  
\label{fig:appendix} 
\end{figure}

Looking at the left panel of Figure~\ref{fig:appendix}, where $ES_1$ (blue dotted) and $ES_2$ (orange) are the untilted and tilted ``fronts'', respectively.  The tilted front is obtained by rotating the untilted circular front of radius $r$ around Earth ($E$) by an angle $\alpha$, which moves its center from $O_1$ to $O_2$. The angle between the chords $ES_1$ and $ES_2$ is equal to $\alpha$ only to first order in $\alpha$ and $\Delta\theta$. To this order, the tilted front can be understood as a deflection of the shock front by an angle of $\alpha$ with respect to the radial direction. It also indicates that it is equivalent to considering the tilting of the $ES_1$ planar segment into $ES_2$.  We use this planar-segment approach, tilted with respect to the bisector of the two observers rather than with respect to the GSE $x$ direction, to derive the corrected equation.

To derive the corrected equation, we consider two observers, at heliocentric distances $r_0$ and $r = r_0+r_1$ and separated by an angle of $\Delta \theta$.  Here, $\alpha$ is the tilt of the front at the distance $r$ of the downstream observer, i.e. near 1~au for a sub-L1 monitor at $r_0$. We take $\Delta\theta > 0$ when the upstream observer (at $r_0$) is east of the downstream observer (at $r$), i.e.\ with the same sign as $\Delta y$ in GSE coordinates, and $\alpha > 0$ for a front tilted westward, in the direction of the Parker spiral. If there is no tilt/deflection of the shock front, the time to propagate from one spacecraft to the other is simply $t = \frac{r_1}{V}$, as represented by the dotted circle in the right panel of Figure~\ref{fig:appendix}. The key is to determine the additional distance, $\Delta r$ that the shock front needs to propagate due to a tilt of the shock front by an angle $\alpha$. To match Equation~\ref{eq:OMNI}, one needs to take $\alpha = n \Phi_\mathrm{Parker}$, where $\Phi_\mathrm{Parker}$ is the Parker spiral angle. For $n$=0.2--0.5, $\alpha = 15^\circ \pm 10^\circ$ near 1~au. Using the bisector between the two spacecraft and introducing $d = r \cos(\Delta \theta/2)$, we first consider the triangle O$M_2E_2$ then  O$M_1E_1$ to obtain $\Delta r$, then the two right-angle triangles $MM_1S_1$ and $MM_2E_2$ with angles $\alpha$. 

\begin{eqnarray*}
\Delta d & = & \Delta r \cos(\Delta \theta/2)\\
\Delta d & = & r \sin(\Delta \theta/2) \tan\alpha + (r+ \Delta r) \sin(\Delta \theta/2) \tan\alpha \\
\end{eqnarray*}

Equating the two equations and simplifying:
\begin{equation}
\Delta r = 2 r \frac{\tan(\Delta \theta/2)\tan\alpha}{1- \tan( \Delta \theta/2)\tan\alpha } \label{eq:OMNI_new}
\end{equation}

Therefore, the total distance that the tilted shock needs to propagate to reach the second spacecraft is $r_1 + \Delta r$.  The denominator $1 - \tan(\Delta\theta/2)\tan\alpha$ introduces an east/west asymmetry that is absent from Equation~\ref{eq:OMNI}: for a westward tilt ($\alpha > 0$), the additional distance for an observer east of the Sun-Earth line is (slightly) larger than the reduction for an observer west of it at the same separation.  Note that using the OMNI formula with $\Delta y = 2 r \tan(\Delta \theta/2)$, the two formulae differ by less than about 5\% (+5.2\% east and $-4.7$\% west of the Sun-Earth line) for $|\Delta \theta| \le 21^\circ$ with $\alpha = \pm 15^\circ$.  Also, taking the formula in the small-angle limit, Equation~\ref{eq:OMNI_new} becomes Equation~\ref{eq:OMNI} as expected.

\bibliography{thesis_new}
\bibliographystyle{aasjournal}


\end{document}